\documentclass[aps,reprint,amsmath,amssymb,superscriptaddress]{revtex4-2}
\usepackage{graphicx}
\usepackage{hyperref}
\hypersetup{hidelinks,pdfborder={0 0 0},
  pdftitle={Engineering spatial dispersion in aperiodic metagratings for extremely wide-angle absorption},
  pdfauthor={Kaiqi Xiao, Junxin Liu, Xuchen Wang}}
\graphicspath{{Figures/}}
\begin{document}
\title{Engineering spatial dispersion in aperiodic metagratings for extremely wide-angle absorption}
\author{Kaiqi Xiao}
\thanks{These authors contributed equally to this work.}
\affiliation{College of Physics and Optoelectronic Engineering, Harbin Engineering University, Harbin 150001, China}
\author{Junxin Liu}
\thanks{These authors contributed equally to this work.}
\affiliation{College of Physics and Optoelectronic Engineering, Harbin Engineering University, Harbin 150001, China}
\author{Xuchen Wang}
\email{xuchen.wang@hrbeu.edu.cn}
\affiliation{College of Physics and Optoelectronic Engineering, Harbin Engineering University, Harbin 150001, China}
\begin{abstract}
Spatial dispersion plays a fundamental role in determining the angular response of electromagnetic metasurfaces. Wide-angle absorption requires a metasurface to maintain impedance matching as the incidence angle varies, a particularly challenging task for transverse-electric (TE) and transverse-magnetic (TM) polarizations, whose wave impedances exhibit opposite angular dependencies. Here, rather than suppressing spatial dispersion, we deliberately engineer it through electromagnetic nonlocality enabled by aperiodicity. By tailoring the aperiodic distribution of particle polarizabilities in a metagrating, we control the collective electromagnetic response to accommodate the distinct impedance-matching conditions of different incident waves. We experimentally demonstrate efficient absorption over an exceptionally wide angular range for both polarizations using a passive metagrating only one-tenth of the free-space wavelength thick. This work establishes a route to engineering spatial dispersion through aperiodicity and opens opportunities for controlling the angular response of electromagnetic and photonic devices.
\end{abstract}
\maketitle

\section{Introduction}

Spatial dispersion plays a fundamental role in determining
the electromagnetic response of metasurfaces~\cite{monticone2025nonlocality,achouri2022multipolar}.
While frequency dispersion governs their responses to waves
at different frequencies, spatial dispersion determines
their responses to waves with different tangential wavenumbers.
One particularly challenging functionality in this context
is electromagnetic absorption, which has attracted considerable
interest in the metamaterial and metasurface
communities~\cite{Landy2008,Watts2012,Chen2012,Tuong2013,Radi2015}.
Compared with conventional absorbers, such as Dallenbach
layers~\cite{Dallenbach1938,firestein2024optimal} and Salisbury
screens~\cite{Salisbury1952}, metasurface absorbers offer
greater flexibility in achieving impedance matching within
a subwavelength thickness.
However, as the incidence angle varies, both the wave
impedance of the incident wave and the input impedance
of the absorber change.
Wide-angle absorption therefore requires the spatial
dispersion of the absorber to compensate for the angular
variation of the incident wave impedance.
This becomes particularly challenging for dual-polarized
absorption, since the wave impedances of transverse-electric
(TE) and transverse-magnetic (TM) waves exhibit opposite
angular dependencies.

Various approaches have been explored to improve the angular
stability of electromagnetic absorbers, including electrically
tunable materials and
components~\cite{Xue2021,WangTretyakov2018,Linder2016,Zhao2013,Qin2025,pitilakis2020multi},
engineered bulk media and spatially varying material
profiles~\cite{Tretyakov1998,TirkeyGupta2019,
Li2024KramersKronig,Ye2017},
as well as high-impedance surfaces and tailored unit-cell
geometries~\cite{TretyakovMaslovski2003,Luukkonen2009WideAngle,
NguyenLim2017Hybrid,NguyenLim2018ERA}.
Nevertheless, simultaneously maintaining high absorptivity
and wide angular coverage remains challenging for thin
metasurfaces with local electromagnetic responses.
As revealed previously~\cite{shastri2021existence}, there is a fundamental trade-off between absorptivity and omnidirectionality in thin metasurface absorbers. 

Rather than attempting to suppress spatial dispersion,
an alternative approach is to deliberately engineer it
through electromagnetic nonlocality.
In a nonlocal meta-structure, the induced current at a given
position depends on the external excitation across the
surface through electromagnetic interactions between
its constituent elements.
By tailoring the collective response of the surface,
different incident waves can excite distinct current distributions
that accommodate different impedance-matching conditions.
This principle has been explored in periodic mushroom-type
metasurfaces~\cite{Zhirihin2017}, spatially modulated
metasurfaces~\cite{Wang2020Multichannel},
multichannel metagratings~\cite{YashnoEpstein2022},
and optical metasurfaces with engineered angular
dispersion~\cite{Zhang2020AngularDispersion}.
However, extending multichannel absorption from discrete
incidence angles to a continuous angular range is already
challenging for a single polarization.
The challenge becomes considerably more demanding when
both polarizations are considered simultaneously, as the
wave impedances of TE and TM waves exhibit opposite
angular dependencies.
Achieving dual-polarized wide-angle absorption therefore
requires substantially greater flexibility in engineering
the nonlocal electromagnetic response.

Metagratings provide a versatile platform for engineering
collective electromagnetic responses through discrete
scattering elements~\cite{epstein2017unveiling,Radi2017,rabinovich2018analytical,liu2023reflectarrays}.
In particular, aperiodic metagratings offer additional
spatial degrees of freedom by removing the constraints
imposed by the repetition of a prescribed
supercell~\cite{popov2021non,li2024reconfigurable}.
By relaxing the constraint of translational symmetry,
aperiodic metagratings allow the electromagnetic properties
of their constituent elements to be tailored across the
aperture with far greater freedom.
This expanded design space enables more flexible control
of the collective electromagnetic response and its dependence
on the tangential wavenumber.

In this work, we engineer electromagnetic nonlocality in
aperiodic metagratings to realize dual-polarized wide-angle
absorption.
We develop an analytical framework based on coupled
electric dipoles, explicitly accounting for the electromagnetic
interactions between scattering elements.
By optimizing the aperiodic distributions of particle
polarizabilities, we tailor the spatially dispersive
response of the metagrating to accommodate different
illumination conditions.
The proposed concept is experimentally demonstrated using
a resistor-loaded metagrating with a thickness of only
one-tenth of the free-space wavelength.
The measured absorptance remains close to $90\%$
for both polarizations over a wide range of incidence angles,
without any adjustment of the metagrating configuration.
Beyond electromagnetic absorption, the proposed approach
provides a framework for engineering spatial dispersion
in nonlocal electromagnetic and photonic structures.

\section{Theory and results}

\subsection{Theoretical framework for engineering spatial dispersion}
\label{sec:theory}

\begin{figure*}[t]
\centering
\includegraphics[width=0.62\textwidth]{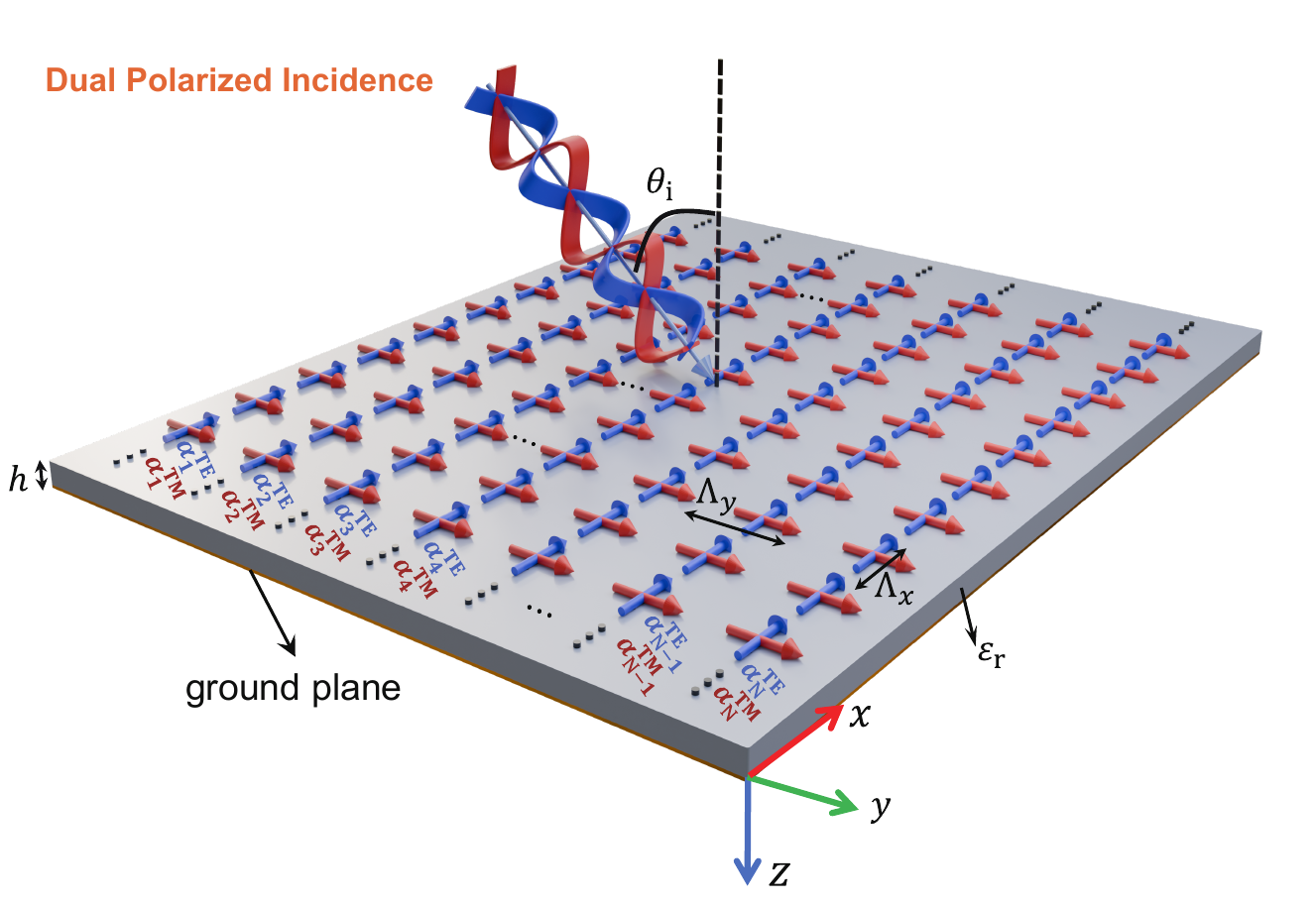}
\caption{Concept of a dual-polarized aperiodic metagrating. The electric dipoles are identical within each row, while their polarizabilities $\alpha_n^{\mathrm{TE}}$ and $\alpha_n^{\mathrm{TM}}$ vary aperiodically from row to row.}
\label{fig:concept}
\end{figure*}

To engineer the spatial dispersion of a metasurface, we consider an aperiodic metagrating consisting of $N$ rows of electrically small scattering particles placed at $z=-h$ in front of a perfect electric conductor (PEC) ground plane at $z=0$ (Fig.~\ref{fig:concept}). The particles are periodically arranged along the $x$-direction with a subwavelength period $\Lambda_x$, while the rows are uniformly spaced along the $y$-direction at positions $y_n=(n-1)\Lambda_y$. Although the particles occupy regular lattice positions, their electromagnetic responses vary aperiodically along the $y$-direction through the spatial distribution of their polarizabilities.

For plane-wave illumination in the $yz$-plane, transverse-electric (TE) and transverse-magnetic (TM) waves excite electric dipole moments along the $x$- and $y$-directions, respectively. Assuming negligible cross-polarization coupling, the two polarizations can be described using a unified formulation. Within the equivalent-line-source model, the effective electric dipole moment associated with one particle period along $x$ in the $n$th row satisfies \cite{shklarsh2023semianalytically}
\begin{equation}
 p_n^\tau=\alpha_n^\tau E_n^{\tau,\mathrm{loc}}
 \label{eq:main_dipole}
\end{equation}
where $\tau\in\{\mathrm{TE},\mathrm{TM}\}$ denotes the polarization, with $p_n^{\mathrm{TE}}=p_{x,n}$, $E_n^{\mathrm{TE},\mathrm{loc}}=E_{x,n}^{\mathrm{loc}}$, $p_n^{\mathrm{TM}}=p_{y,n}$ and $E_n^{\mathrm{TM},\mathrm{loc}}=E_{y,n}^{\mathrm{loc}}$. Here, $p_n^\tau/\Lambda_x$ and $\alpha_n^\tau/\Lambda_x$ denote the equivalent line dipole moment and line polarizability, respectively, while $p_n^\tau$ and $\alpha_n^\tau$ are their corresponding per-period normalizations. The particles within each row are treated collectively, and their direct intrarow interactions are not explicitly evaluated in the equivalent-line-source model. The field $E_n^{\tau,\mathrm{loc}}$ is the sum of the external field, the fields from the other rows, and the fields reflected from the ground plane.

Since the particles are periodically repeated along the $x$-direction with a subwavelength period, each row can be approximated as an equivalent line source with current amplitude $I_n^\tau=j\omega p_n^\tau/\Lambda_x$, where the time dependence $e^{j\omega t}$ is assumed. The local field exciting each row can therefore be expressed as
\begin{equation}
 E_n^{\tau,\mathrm{loc}}=E_n^{\tau,\mathrm{ext}}+\sum_{m=1}^{N}G_{nm}^\tau p_m^\tau
 \label{eq:main_local}
\end{equation}
where $E_n^{\tau,\mathrm{ext}}$ is the external electric field in the absence of the scattering particles, including the incident wave and its reflection from the ground plane. The term $G_{nm}^\tau p_m^\tau$ is the tangential electric field radiated by row $m$ at row $n$, including its reflection from the ground plane. Thus, $G_{nm}^\tau$ is the corresponding field per unit effective dipole moment associated with one period along $x$. When $m=n$, only the field returned by the ground plane is included, since the direct self-field of the equivalent line source is excluded by the adopted reference-polarizability convention.

For an air-filled spacer, the external field is the sum of the incident wave and its reflection from the ground plane. For the two polarizations, it is given by
\begin{equation}
\begin{aligned}
 E_n^{\mathrm{TE},\mathrm{ext}}&=E_0(1-e^{-2jk_zh})e^{-jk_yy_n},\\
 E_n^{\mathrm{TM},\mathrm{ext}}&=E_0\cos\theta_{\mathrm i}(1-e^{-2jk_zh})e^{-jk_yy_n}
\end{aligned}
\label{eq:main_excitation}
\end{equation}
where $E_0$ is the incident electric-field amplitude, $k_y=k\sin\theta_{\mathrm i}$ and $k_z=k\cos\theta_{\mathrm i}$ are the tangential and normal components of the free-space wavevector, respectively, $k=\omega\sqrt{\mu_0\varepsilon_0}$ is the free-space wavenumber, and $\theta_{\mathrm i}$ is the incidence angle. Thus, varying the incidence angle changes both the amplitude and spatial phase distribution of the external excitation.

Substituting Equation~\eqref{eq:main_local} into Equation~\eqref{eq:main_dipole} and collecting the induced dipole moments into a vector, the electromagnetic response of the entire metagrating is described by a system of coupled linear equations:
\begin{equation}
 \left[(\boldsymbol{\alpha}^\tau)^{-1}-\mathbf G^\tau\right]\mathbf{p}^\tau=\mathbf{E}_{\mathrm{ext}}^\tau
 \label{eq:main_matrix}
\end{equation}
where $\mathbf{p}^\tau=(p_1^\tau,\ldots,p_N^\tau)^{\mathrm T}$, $\boldsymbol{\alpha}^\tau=\operatorname{diag}(\alpha_1^\tau,\ldots,\alpha_N^\tau)$, $\mathbf{E}_{\mathrm{ext}}^\tau=(E_1^{\tau,\mathrm{ext}},\ldots,E_N^{\tau,\mathrm{ext}})^{\mathrm T}$, and $\mathbf G^\tau$ is the electromagnetic interaction matrix.

To see how the spatial distribution of polarizabilities affects the angular response, we solve Equation~\eqref{eq:main_matrix} for the dipole moments:
\begin{equation}
 \mathbf{p}^\tau=\underbrace{\left[(\boldsymbol{\alpha}^\tau)^{-1}-\mathbf G^\tau\right]^{-1}}_{\displaystyle\mathbf K^\tau}\mathbf{E}_{\mathrm{ext}}^\tau
 \label{eq:main_nonlocal}
\end{equation}
Here, $\mathbf K^\tau$ is the nonlocal response matrix. Its off-diagonal elements describe how the external field at one row contributes to the dipole moment of another. At a given frequency, $\mathbf G^\tau$ is fixed by the geometry of the array and its electromagnetic environment. We can nevertheless tailor $\mathbf K^\tau$ by varying the polarizabilities from row to row. Since changing the incidence angle changes the external field vector, this allows us to design the collective response to different incident waves.

To evaluate the absorption performance, we calculate the electromagnetic power dissipated within the lossy scattering particles, neglecting loss in the substrate and ground plane. The power extracted from the local field by each row is partly radiated and partly dissipated. Subtracting the radiation power of the equivalent line source from the extracted power gives the dissipated power~\cite{tretyakov2003analytical}. The absorptance of the metagrating is consequently expressed as
\begin{equation}
 A^\tau(\theta_{\mathrm i})=\frac{\displaystyle\sum_{n=1}^{N}(P_{\mathrm{ext},n}^\tau-P_{\mathrm{rad},n}^\tau)}{P_{\mathrm{inc}}}
 \label{eq:main_absorptance}
\end{equation}
where $P_{\mathrm{ext},n}^\tau$ and $P_{\mathrm{rad},n}^\tau$ are the extracted power and the radiation power of the $n$th equivalent line source, respectively. All powers are evaluated per unit length along the $x$-direction.

The incident power is calculated over the projected geometric aperture of the metagrating as
\begin{equation}
 P_{\mathrm{inc}}=\frac{|E_0|^2}{2\eta_0}N\Lambda_y\cos\theta_{\mathrm i}
 \label{eq:main_incident}
\end{equation}
where $\eta_0$ is the free-space wave impedance. For a finite-width array, the effective absorption aperture may exceed its geometric aperture, leading to a normalized absorptance greater than unity, a phenomenon known as superabsorption~\cite{li2024going}.

For any given distribution of particle polarizabilities, we can now calculate the induced dipole moments and the resulting absorptance at different incidence angles. We use this relationship below to find a fixed polarizability distribution that produces high absorption for both polarizations.

\subsection{Engineering spatial dispersion for wide-angle absorption}
\label{sec:numerical}

\begin{figure*}[t]
\centering
\includegraphics[width=\linewidth,height=0.60\textheight,keepaspectratio]{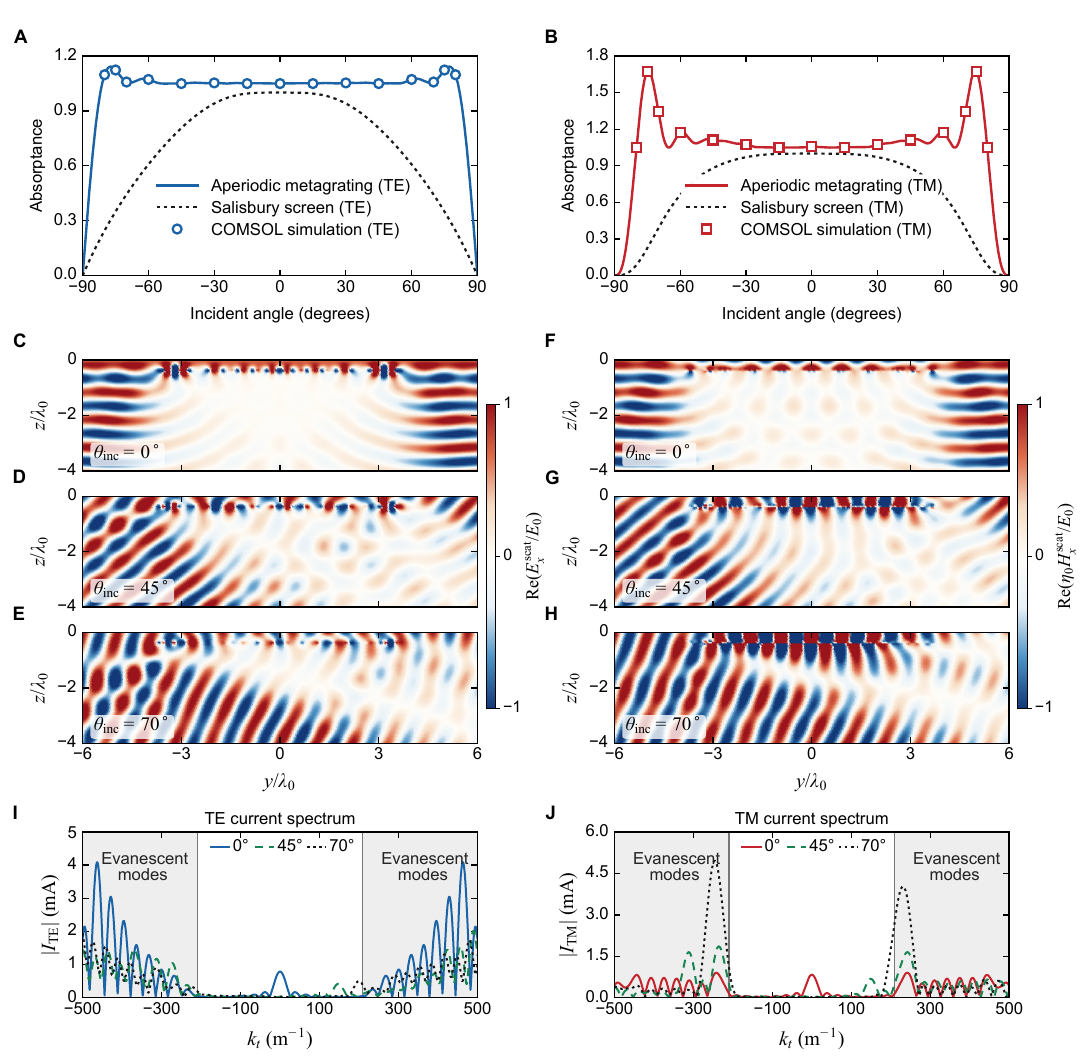}
\caption{Dual-polarized wide-angle absorption of an idealized aperiodic metagrating. (A and B) Angular absorption responses for transverse-electric (TE) and transverse-magnetic (TM) polarizations, respectively, obtained from the analytical model and COMSOL field integration using the same equivalent dipole moments, together with the responses of a generalized Salisbury screen of the same thickness. (C to E) Scattered-field distributions under TE illumination at incidence angles of $0^\circ$, $45^\circ$, and $70^\circ$, respectively. (F to H) Corresponding scattered-field distributions under TM illumination. (I and J) Tangential-wavenumber spectra of the induced currents for TE and TM polarizations, respectively. The scattered fields are defined as the total fields minus the incident fields and thus include the reflection from the perfect electric conductor (PEC) ground plane.
The displayed quantities are
$\operatorname{Re}(E_x^{\mathrm{scat}}/E_0)$
and $\operatorname{Re}(\eta_0 H_x^{\mathrm{scat}}/E_0)$
for TE and TM polarizations, respectively.
The shaded regions in (I and J) indicate the evanescent
spectral components satisfying $|k_{\mathrm t}|>k$.}
\label{fig:air_results}
\end{figure*}

We first ask how much the angular response can be improved by tailoring the particle polarizabilities, before considering the constraints of a particular physical implementation. For this purpose, we start with an air-filled spacer, for which the electromagnetic interactions can be evaluated analytically. The metagrating consists of $N=50$ rows of scattering particles with a row spacing of $\Lambda_y=0.15\lambda_0$ and a spacer thickness of $h=0.355\lambda_0$, where $\lambda_0$ is the free-space wavelength at the design frequency of 10~GHz.

We use a genetic algorithm to optimize the spatial distributions of the particle polarizabilities for wide-angle absorption. For each candidate distribution, we calculate the absorption of both polarizations using the model in the coupled-dipole framework above. The objective function is defined as
\begin{equation}
 T=-\sum_{q=1}^{N_q}\sum_{\tau\in\{\mathrm{TE},\mathrm{TM}\}}A^\tau(\theta_{\mathrm i,q})
 \label{eq:main_objective}
\end{equation}
where $N_q$ is the number of incidence angles sampled
within $0^\circ \leq \theta_{\mathrm i}<90^\circ$,
with the optimization samples extending up to $80^\circ$. Minimizing $T$ maximizes the average absorptance over these angles and both polarizations. We impose mirror symmetry on the polarizability distributions so that the absorption response is the same for positive and negative incidence angles. At this stage, the polarizabilities for TE and TM polarizations are independently optimized as continuous complex variables subject to passivity constraints, allowing us to explore the design potential of the proposed concept.

Figure~\ref{fig:air_results}(A, B) shows the angular absorption responses of the optimized aperiodic metagrating for TE and TM polarizations, respectively. The analytical predictions agree well with the absorptance obtained from COMSOL field integration using the same equivalent dipole moments at the sampled incidence angles. The analytical results demonstrate aperture-normalized absorptance exceeding unity over a broad angular range within $-80^\circ$ to $80^\circ$ for both polarizations. This phenomenon is known as
superabsorption~\cite{bohren1983can,li2024going}, as discussed in the coupled-dipole framework above. This effect diminishes as the array size increases. For comparison, a generalized Salisbury screen with the same spacer thickness is considered, with a uniform sheet impedance of
$Z_s=\eta_0/[1+j\cot(kh)]\approx
(235.21+j\,182.45)~\Omega/\square$
to achieve impedance matching at normal incidence. Its absorptance decreases substantially with increasing incidence angle, reaching approximately 44\% and 39\% at $70^\circ$ for TE and TM polarizations, respectively. In contrast, the aperiodic metagrating maintains high absorptance for both polarizations throughout the considered angular range.

To understand the physical mechanism underlying this behavior, we examine the scattered-field distributions under plane-wave illumination at incidence angles of $0^\circ$, $45^\circ$, and $70^\circ$ (Fig.~\ref{fig:air_results}(C--H)). The scattered fields include the reflection from the PEC ground plane, with the strong fields outside the array predominantly arising from the reflection
by the uncovered PEC regions. For both polarizations, residual fields are visible away from the metagrating, particularly at oblique incidence, while pronounced field variations appear near the particles. These near-field variations indicate the excitation of evanescent spatial harmonics. Although these harmonics do not directly radiate into the far field, they contribute to the local exciting fields of the particles and mediate electromagnetic interactions across the array.

The tangential-wavenumber spectrum of the
induced currents is defined as
\begin{equation}
    \widetilde I^\tau(k_{\mathrm t})
    =
    \sum_{n=1}^{N}
    I_n^\tau e^{jk_{\mathrm t}y_n}
    \label{eq:current_spectrum}
\end{equation}
where $I_n^\tau=j\omega p_n^\tau/\Lambda_x$.
The current spectra in Fig.~\ref{fig:air_results}(I, J)
are evaluated for an incident electric-field amplitude of $E_0=1~\mathrm{V/m}$.

Further insight is obtained by examining the tangential-wavenumber spectra of the induced currents (Fig.~\ref{fig:air_results}(I, J)). Within the propagating region ($|k_{\mathrm t}|\leq k$),
the current spectral component at
$k_{\mathrm t}=k\sin\theta_{\mathrm i}$
radiates in the specular direction and contributes
to the cancellation of the wave reflected from
the ground plane.

Interestingly, under oblique TM incidence, strong near fields 
are excited across the metagrating (see the black dotted line 
in Fig.~\ref{fig:air_results}(J)). These enhanced near fields facilitate 
energy coupling to the lossy particles, contributing to the 
pronounced superabsorption observed at large incidence angles, 
as shown in Fig.~\ref{fig:air_results}(B).

The same polarizability distribution thus gives rise to different current spectra as the incidence angle changes. By tailoring the collective response, we can suppress reflection for both polarizations despite their different impedance-matching requirements. So far, however, the complex polarizabilities have been treated as independently adjustable quantities. We next examine whether a similar response can be obtained with realistic scattering particles.

\subsection{Practical realization of the aperiodic metagrating}
\label{sec:implementation}

\begin{figure*}[t]
    \centering
    \includegraphics[
        width=\linewidth,
        height=0.67\textheight,
        keepaspectratio
    ]{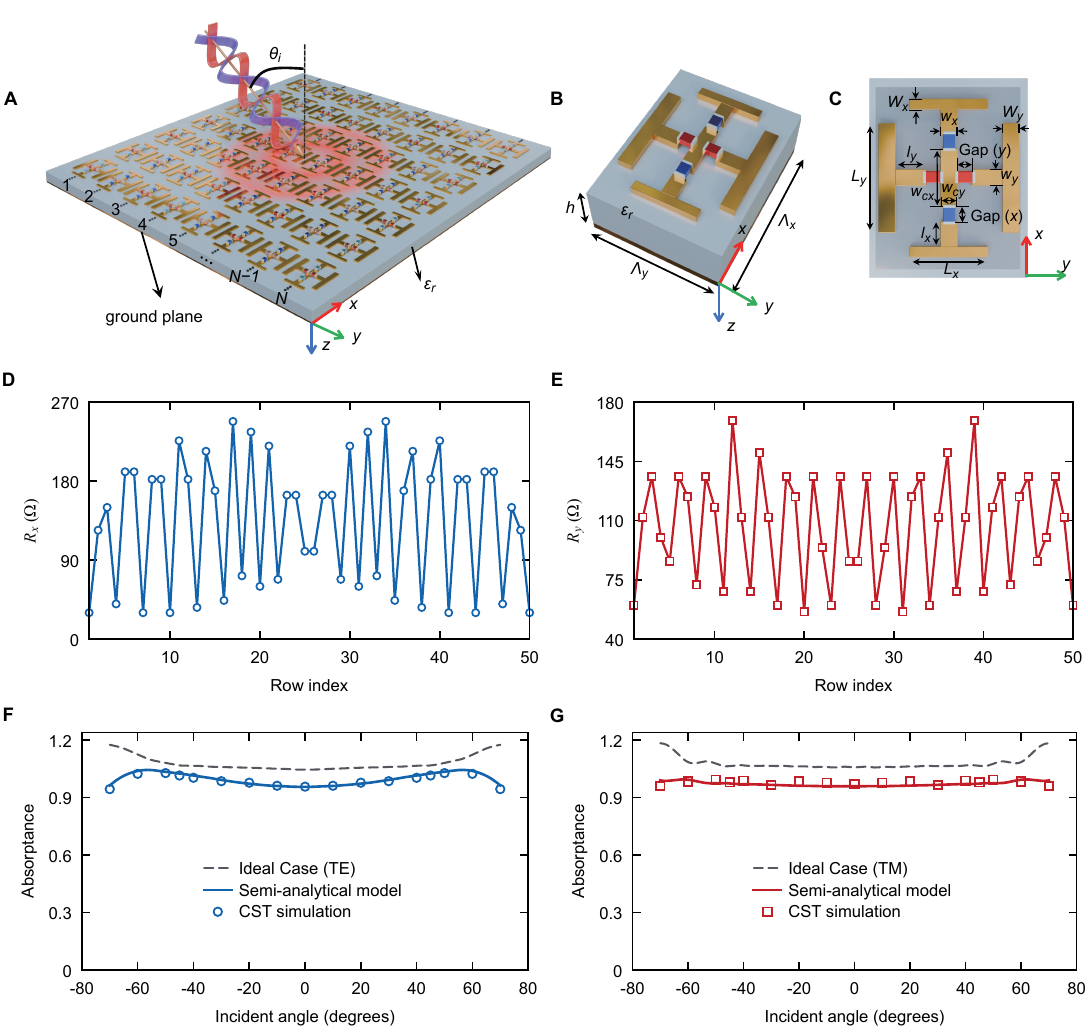}
    \caption{Practical realization of the aperiodic metagrating. 
    (A) Configuration of the aperiodic metagrating consisting of 
    resistor-loaded metallic particles printed on a grounded 
    dielectric substrate. 
    (B and C) Perspective and top views of the resistor-loaded 
    Jerusalem-cross scattering particle. 
    (D and E) Optimized spatial distributions of the summed nominal loading resistances $R_x$ and $R_y$, respectively.
    (F and G) Angular absorption responses for transverse-electric (TE) and transverse-magnetic (TM) polarizations, 
    respectively. The dashed curves represent the idealized design 
    with continuously optimized polarizabilities, while the solid 
    curves and open markers represent the semianalytical predictions 
    and full-wave simulation results obtained using CST Microwave Studio for the realizable design, 
    respectively.}
    \label{fig:practical}
\end{figure*}

Having demonstrated the feasibility of engineering spatial dispersion 
using an idealized aperiodic metagrating, we now proceed to its practical 
realization using resistor-loaded metallic particles printed on a grounded 
dielectric substrate. 

The configuration of the proposed metagrating is illustrated in 
Fig.~\ref{fig:practical}(A). The structure consists of $N=50$ rows of 
scattering particles with lattice spacings of $\Lambda_x=6$~mm and 
$\Lambda_y=4.5$~mm along the $x$- and $y$-directions, respectively. 
The particles are printed on a grounded dielectric substrate 
with a relative permittivity of $\varepsilon_{\mathrm r}=2.55$, 
a loss tangent of $\tan\delta=0.0013$, and a thickness of $h=3$~mm, 
corresponding to one-tenth of the free-space wavelength at the 
design frequency of 10~GHz. In the numerical model, the dielectric substrate is treated as lossless and all metallic parts as PECs, so that power dissipation occurs only in the loading resistors.

Compared with the air-filled spacer considered in 
the wide-angle absorption subsection above, the dielectric substrate modifies both 
the external excitation and the electromagnetic interactions between 
the scattering particles. While the coupled-dipole formulation 
developed in the coupled-dipole framework above remains unchanged, the interaction 
matrix $\mathbf G^\tau$ and the external excitation vector 
$\mathbf{E}_{\mathrm{ext}}^\tau$ need to be recalculated. Since the 
electromagnetic interactions in the presence of the grounded dielectric 
substrate cannot readily be expressed in closed form, we evaluate 
both quantities numerically using COMSOL Multiphysics.

We next consider how to realize scattering particles with different 
polarizabilities for both polarizations. As shown in 
Fig.~\ref{fig:practical}(B, C), each scattering particle consists of 
a Jerusalem cross loaded with four lumped resistors. The two 
orthogonal arms support electric currents along the $x$- and 
$y$-directions, allowing the particle polarizabilities associated 
with TE and TM illumination to be tailored through the corresponding loading resistances $R_x$ and $R_y$. Here, $R_x$ and $R_y$ denote the sums of the nominal resistance values of the two identical resistors along the $x$- and $y$-directions, respectively. In this way, all particles 
can have identical geometries, and aperiodicity is introduced 
solely through the spatial distribution of the loading resistances, with only commercially available resistor values considered.

To design the aperiodic metagrating using the coupled-dipole model, 
we need to establish the relationship between the loading resistances 
and the particle polarizabilities. For this purpose, we perform 
periodic unit-cell simulations in CST Microwave Studio for different 
combinations of $R_x$ and $R_y$. The effective polarizabilities are then retrieved from the simulated reflection coefficients using the periodic equivalent-line-source model, accounting for interactions between the equivalent lines and their interactions with the grounded substrate. 
By repeating this procedure for different resistance combinations, 
we establish a database that relates each resistance pair to its 
corresponding polarizability pair:
\begin{equation}
    (R_x,R_y)\longrightarrow
    (\alpha^{\mathrm{TE}},\alpha^{\mathrm{TM}})
    \label{eq:main_database}
\end{equation}
This database defines the set of polarizability pairs that can be 
physically realized using the considered scattering particles.

With the electromagnetic interaction matrix and the polarizability 
database available, we can now optimize the aperiodic metagrating. 
Unlike the idealized design investigated in the wide-angle absorption subsection above, 
where the polarizabilities for the two polarizations are independently 
optimized as continuous complex variables, here we optimize the loading 
resistances of each row. For a given resistance distribution, the 
corresponding particle polarizabilities are obtained from the database, 
and the absorption responses for different incidence angles and 
polarizations are calculated using the coupled-dipole model. 
Following the same objective function as in 
Equation~\eqref{eq:main_objective}, we jointly optimize the spatial 
distributions of $R_x$ and $R_y$ for wide-angle absorption of both 
polarizations. The optimized 
resistance distributions are shown in Fig.~\ref{fig:practical}(D, E).

Figure~\ref{fig:practical}(F, G) shows the angular absorption responses 
of the optimized metagrating at 10~GHz. To examine the influence 
of the limited design freedom associated with resistive loading, 
we also consider an idealized metagrating on the same grounded 
dielectric substrate, for which the particle polarizabilities are 
optimized as continuous complex variables
subject to the same passivity constraints. As expected, the idealized 
design exhibits slightly better absorption performance owing to 
its greater design freedom. Nevertheless, the realizable metagrating 
maintains an absorptance above 0.9 for both polarizations over the
entire angular range from $0^\circ$ to $70^\circ$. The good agreement between the semianalytical predictions and full-wave simulations further validates the proposed concept. The full-wave absorptance is evaluated from the power dissipated in the loading resistors. The spatial spectra of the 
induced currents and the scattered-field distributions (not shown here) illustrate the same physical mechanism as in the
air-filled-spacer case discussed in
the wide-angle absorption subsection above.

Interestingly, although the metagrating is optimized for wide-angle 
absorption at a single frequency, full-wave simulations also reveal 
relatively broadband absorption at small and moderate incidence 
angles (additional simulation results not shown here). Based on the optimized 
resistance distributions, we fabricate the metagrating and examine 
its absorption performance experimentally in the following section.

\subsection{Experimental demonstration of dual-polarized wide-angle absorption}
\label{sec:experiment}

\begin{figure*}[t]
\centering
\includegraphics[width=\linewidth,height=0.72\textheight,keepaspectratio]{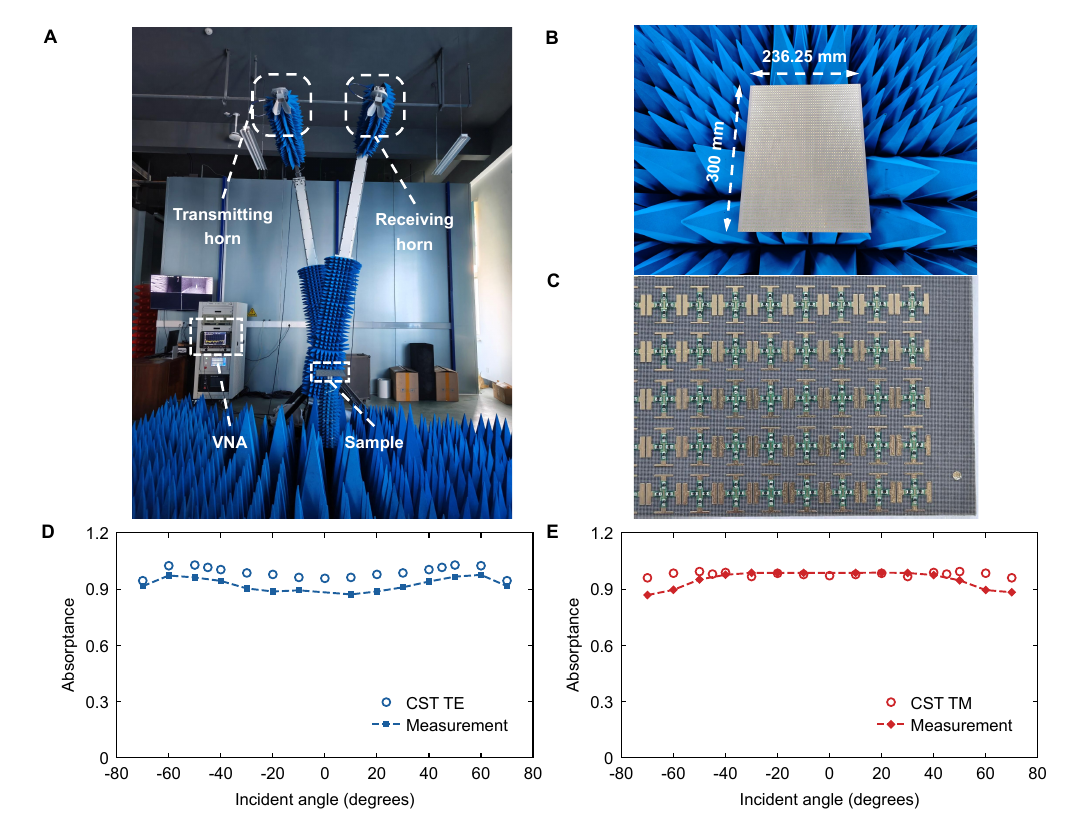}
\caption{Experimental demonstration of the proposed structure. (A) Free-space experimental setup for characterizing the angular absorption response using a vector network analyzer (VNA). (B) Photograph of the fabricated aperiodic metagrating. (C) Enlarged view of the resistor-loaded Jerusalem-cross particles. (D and E) Simulated (CST Microwave Studio) and measured absorptance as a function of incidence angle at 10~GHz for transverse-electric (TE) and transverse-magnetic (TM) polarizations, respectively. All measurements are performed using the same passive metagrating with a fixed distribution of loading resistances.}
\label{fig:experiment}
\end{figure*}

The experimental setup is illustrated in Fig.~\ref{fig:experiment}(A), and the fabricated metagrating is shown in Fig.~\ref{fig:experiment}(B, C). It contains $50\times50$ Jerusalem-cross particles printed on the 3-mm-thick grounded dielectric substrate described above. The sample measures $300\,\mathrm{mm}\times236.25\,\mathrm{mm}$. Each row is loaded with the corresponding pair of resistance values from Fig.~\ref{fig:practical}(D, E), and these values are repeated along $x$. We mainly use 0201 surface-mount resistors with a nominal tolerance of $0.1\%$.

Before measuring the absorption, we need to consider an important difference between a subwavelength periodic metasurface and the present aperiodic metagrating. In an infinitely extended periodic metasurface, the scattering directions are governed by the Floquet--Bloch theorem, and only the specular reflected order propagates when the period is sufficiently small. In contrast, the absence of translational periodicity along the $y$-direction of the proposed metagrating allows electromagnetic waves to be scattered into nonspecular directions. Therefore, a reduction in specular reflection does not necessarily imply high absorption, as part of the incident power may be scattered into other directions. To distinguish absorption from the redistribution of scattered power, we measure the angular distribution of the scattered power rather than only its value in the specular direction.

Figure~\ref{fig:experiment}(D, E) compares the measured angular absorption responses at 10~GHz with full-wave simulations in CST Microwave Studio. 
The measurements cover incidence angles of $10^\circ\leq |\theta_{\mathrm i}|\leq70^\circ$ in steps of $10^\circ$. The measured absorptance remains close to $90\%$
for both polarizations throughout the sampled angular range,
following the overall angular dependence predicted
by the simulations. Some deviations are expected because the fabricated sample, unlike the CST model (infinite in $x$-direction), is finite in both in-plane directions. The additional edges along $x$ can affect scattering and the coupling between particles near the boundaries. Microwave parasitics of the resistors and variations in solder connections may also contribute to the differences.

\section{Discussion and conclusion}
\label{sec:conclusion}
We have shown how aperiodicity can be used to engineer the spatial dispersion of a passive metagrating. By varying the particle polarizabilities from row to row, we tailor the collective electromagnetic response to different incident waves. This allows the same array to accommodate the opposing angular trends of the TE and TM wave impedances. A resistor-loaded metagrating with a thickness of $0.1\lambda_0$ yields measured absorptance close to 90\% for both polarizations at incidence angles up to $70^\circ$ in the investigated plane.

The present structure is aperiodic along one direction. Extending the coupled-dipole formulation to two-dimensional aperiodic arrays would provide additional degrees of freedom to tailor the response for different incidence azimuths. Beyond absorption, the same design principle could be applied to other functionalities that require control of the angular response of electromagnetic and photonic structures.

\section{Methods}

\subsection{Coupled-dipole modeling}

The electromagnetic response of the aperiodic metagrating
is calculated using an equivalent-line-source model.
For the air-filled spacer, the electromagnetic interaction
coefficients are evaluated analytically.
For the grounded dielectric substrate, the interaction
matrix and the external excitation are evaluated numerically
using COMSOL Multiphysics.
The direct self-field of each equivalent line source is
excluded in accordance with the adopted polarizability
convention.

\subsection{Polarizability retrieval and optimization}

The effective particle polarizabilities are retrieved from
the complex reflection coefficients obtained from periodic
unit-cell simulations in CST Microwave Studio.
A database relating the loading resistances to the
corresponding polarizabilities for both polarizations
is established.
The spatial distributions of particle polarizabilities
and loading resistances are optimized using a genetic
algorithm implemented in MATLAB.
Mirror symmetry is imposed to reduce the number of
independent design variables.

\subsection{Numerical simulations}

Two-dimensional simulations in COMSOL Multiphysics
are performed by prescribing the equivalent line sources
obtained from the coupled-dipole model.
The absorptance is evaluated from the net inward
time-averaged Poynting flux across a closed contour
enclosing the metagrating.

Full-wave simulations of the practical metagrating
are performed in CST Microwave Studio, explicitly
modeling the metallic scattering particles, lumped
resistors, and grounded dielectric substrate.
The simulated structure is periodic along the
$x$-direction and finite along the $y$-direction.
The dielectric substrate is treated as lossless,
and all metallic parts are modeled as PECs.
The absorptance is calculated from the total power
dissipated in the loading resistors.

\subsection{Experimental characterization}

The measurement setup is shown in Fig.~\ref{fig:experiment}(A). Two broadband horn antennas connected to a vector network analyzer (VNA) are mounted on a microwave arch. The transmitting horn illuminates the sample at a fixed incidence angle $\theta_{\mathrm i}$, while the receiving horn measures the scattered power at different observation angles $\theta_{\mathrm s}$ in the plane of incidence.  The horns are positioned at a distance $d$ from the sample satisfying $d\gg 2D^2/\lambda_0$, where $D$ is the maximum horn dimension, to reduce near-field effects~\cite{bhattacharyya2013triple}. We use a metallic plate with the same lateral dimensions as the sample as a reflection reference, repeating the angular scan under the same illumination conditions.

For a given incidence angle and polarization,
we sum the measured scattered power over the
accessible observation angles for both the
sample and the reference plate. Since the
ground plane prevents transmission through
the sample, we estimate the absorptance as
\begin{equation}
A_{\mathrm{meas}}^\tau(\theta_{\mathrm i})
=
1-
\frac{
\displaystyle\sum_{\theta_{\mathrm s}\in\Theta_{\mathrm{scan}}}
P_{\mathrm{SAM}}^\tau(\theta_{\mathrm s};\theta_{\mathrm i})
}{
\displaystyle\sum_{\theta_{\mathrm s}\in\Theta_{\mathrm{scan}}}
P_{\mathrm{RMP}}^\tau(\theta_{\mathrm s};\theta_{\mathrm i})
}
\label{eq:main_measured}
\end{equation}
where $P_{\mathrm{SAM}}^\tau$ and
$P_{\mathrm{RMP}}^\tau$ denote the measured
scattered powers of the sample and reference
metallic plate, respectively.
Due to the mechanical constraints of the
microwave arch, the receiving horn is scanned
from $6^\circ$ to $78^\circ$ for negative
incidence angles and from $-78^\circ$ to
$-6^\circ$ for positive incidence angles,
with an angular step of $2^\circ$.
Here, $\Theta_{\mathrm{scan}}$ denotes the
corresponding set of measurement angles.
This method accounts for both specular and
nonspecular scattering within the accessible
angular range in the plane of incidence.
The numerical absorptance is normalized to
the nominal array aperture, whereas the
experimental absorptance is estimated relative
to a metallic reference plate of the same
lateral dimensions as the fabricated sample.

\noindent Additional derivations, retrieval and optimization details, and supporting numerical results are not included in this preprint version.

\renewcommand{\bibsection}{\section*{References}}
\bibliographystyle{apsrev4-2}
\bibliography{references}
\end{document}